\documentclass[aps,pra,preprint,amsmath,amssymb,superscriptaddress,longbibliography,floatfix]{revtex4-2}

\usepackage[T1]{fontenc}
\usepackage{graphicx}
\usepackage{url}
\usepackage{booktabs}
\usepackage{multirow}
\usepackage{makecell}
\usepackage{textcomp}
\usepackage{phonetic}
\usepackage{extarrows}
\usepackage{color}
\usepackage[colorlinks,citecolor=blue,linkcolor=blue,urlcolor=blue]{hyperref}
\usepackage{orcidlink} 
\graphicspath{{figures/}}
\newcommand{\hc}{\mathrm{H.c.}}

\begin{document}
\title{Nonreciprocal molecular phonon laser via coherent--dissipative interference}
\author{Zheng-Yang Wang}
\affiliation{Department of Physics, College of Science, Yanbian University, Yanji, Jilin 133002, China}
\affiliation{Institute of Quantum Science and Technology, Yanbian University, Yanji, Jilin 133002, China}
\author{Xiao-Wei He}
\affiliation{Department of Physics, College of Science, Yanbian University, Yanji, Jilin 133002, China}
\affiliation{Institute of Quantum Science and Technology, Yanbian University, Yanji, Jilin 133002, China}
\author{Xue Han\,\orcidlink{0009-0000-3324-7462}}\email{xuehan@ybu.edu.cn} % Xue Han is a Corresponding author.
\affiliation{Department of Physics, College of Science, Yanbian University, Yanji, Jilin 133002, China}
\affiliation{Institute of Quantum Science and Technology, Yanbian University, Yanji, Jilin 133002, China}
\affiliation{Department of Physics, Ulsan National Institute of Science and Technology, Ulsan 44919, Republic of Korea}
\author{Hong-Fu Wang\,\orcidlink{0000-0002-6778-6330}}\email{hfwang@ybu.edu.cn} % Hong-Fu Wang is also a Corresponding author.
\affiliation{Department of Physics, College of Science, Yanbian University, Yanji, Jilin 133002, China}
\affiliation{Institute of Quantum Science and Technology, Yanbian University, Yanji, Jilin 133002, China}
\affiliation{Institute for Interdisciplinary Quantum Information Technology, Jilin Engineering Normal University, Changchun, Jilin 130052, China}
\affiliation{Jilin Engineering Laboratory for Quantum Information Technology, Changchun, Jilin 130052, China}
\author{Shou Zhang\,\orcidlink{0009-0006-5134-5203}}\email{szhang@ybu.edu.cn} % Shou Zhang is also a Corresponding author.
\affiliation{Department of Physics, College of Science, Yanbian University, Yanji, Jilin 133002, China}
\affiliation{Institute of Quantum Science and Technology, Yanbian University, Yanji, Jilin 133002, China}
\begin{abstract}
Unequal pump injection can favor one excitation port of a phonon laser even when optical transmission is reciprocal. We propose a nonreciprocal molecular phonon laser in which light reaches a plasmonic nanogap along two interfering paths. We take the ratio of the plasmonic to optical excitation thresholds at reciprocal transmission as a reference. When the pump is resonant with the lossy auxiliary cavity, the fractional change in this ratio equals the weak-probe transmission contrast. The threshold ratio also determines how to reproduce the nonlinear phonon statistics through the other port. At fixed loop phase, equal multiples of the respective thresholds yield the same mean phonon number and equal-time second-order correlation. Collective coupling of $1000$ molecules lowers the threshold for optical excitation to $0.40\,\mu\mathrm W$ at a vibrational frequency of $20\,\mathrm{THz}$. With the optical cavity tuned to the pump, varying the loop phase at a fixed power of $1.80\,\mu\mathrm W$ switches the above-threshold response from optical to plasmonic excitation. At $300\,\mathrm K$, phonon bunching decreases for plasmonic excitation and increases for optical excitation. Our scheme uses optical interference to select the excitation port of a mid-infrared phonon laser without a magnetic bias.
\end{abstract}
\makeatletter
\preprintsty@sw{\let\frontmatter@abstract@produce\relax}{}%
\maketitle
\preprintsty@sw{\clearpage\unvbox\absbox}{}%
\makeatother

\section{Introduction}
Phonon lasers generate coherent, self-sustained mechanical oscillations of interest for precision force sensing, acoustic imaging, and vibration control~\cite{Aspelmeyer2014,Liu2021Sensor,Guha2020Sensor,Khurgin2012}. Stimulated phonon emission has been demonstrated across a range of physical platforms, including trapped ions~\cite{Vahala2009}, coupled optical microresonators~\cite{Grudinin2010,Wang2017LowThreshold}, electromechanical resonators~\cite{Mahboob2013}, and optically levitated particles~\cite{Pettit2019,Kuang2023}. In cavity optomechanics, radiation-pressure interactions between optical fields and mechanical motion enable optically pumped mechanical amplification~\cite{Wang2014Gain,He2016Dynamical}. Subsequent studies have extended the control of mechanical gain and laser thresholds through non-Hermitian gain--loss engineering and exceptional points~\cite{Jing2014,Wang2018Polarization,Zhang2018EP}, dissipative coupling~\cite{Zhang2022Dissipative}, phase-controlled driving~\cite{Zhang2018Phase,Zhang2023TwoDrive}, optical feedback~\cite{Parsa2024,Cao2026Feedback}, and quantum interference~\cite{Lei2023}.

Nonreciprocal optical transmission offers a way to select which input drives the mechanical vibration. Breaking Lorentz reciprocity, under which transmission amplitudes remain invariant upon exchanging source and detector, allows unidirectional signal routing and isolation against backscattering~\cite{Jalas2013,Caloz2018}. In photonics, magnetic-free optical nonreciprocity has been realized via spatiotemporal modulation and synthetic gauge fields~\cite{Yu2009,Sounas2017,Fang2012,Tzuang2014,Schmidt2015,Chen2021Gauge}, as well as reservoir engineering and coherent--dissipative interference~\cite{Metelmann2015,Huang2021Loss,Huang2023Loss}. In the latter mechanism, an intermediate lossy mode induces a direction-independent phase lag in an indirect coupling channel. Balancing this dissipative pathway against a direct coherent coupling yields asymmetric forward and backward transfer~\cite{Li2024QuantumLoss,Yi2026ThreeModes}. Related interference mechanisms have been demonstrated for nonreciprocal transmission in optomechanical circuits~\cite{Ruesink2016,Shen2016,Peterson2017,Bernier2017,Fang2017} and explored for chiral light--matter interactions in hybrid plasmonic--photonic cavities~\cite{Liu2026}. For phonon lasers, directional mechanical amplification has been proposed using the Sagnac--Fizeau shift in spinning resonators~\cite{Jiang2018,Xu2021Nonrec}, directional optical squeezing in nonlinear cavities~\cite{Lu2024,Zhou2024Squeezing}, dissipation-engineered cavity magnomechanics~\cite{Li2025}, and nonreciprocal cavity coupling~\cite{Wang2025NonreciprocalCoupling}. The mechanical frequencies in these proposals are typically in the megahertz range, where thermal fluctuations strongly populate the mechanical mode at room temperature.

Molecular cavity optomechanics provides an alternative regime characterized by high-frequency vibrations and enhanced optomechanical coupling~\cite{Roelli2016,Schmidt2016,Esteban2022,Roelli2024Review}. Confining optical fields to subwavelength nanogaps around Raman-active molecules yields single-photon optomechanical coupling rates orders of magnitude larger than those in microfabricated optomechanical resonators. This coupling supports single-molecule Raman detection~\cite{Kneipp1997,Nie1997,Zhang2013,Benz2016}, vibrational pumping and optomechanical spring shifts~\cite{Lombardi2018,Jakob2023,Jakob2025}, and continuous-wave infrared-to-visible frequency upconversion~\cite{Chen2021,Xomalis2021}. Because molecular vibrations typically oscillate at tens of terahertz, their thermal occupation remains well below unity even at room temperature. Bare plasmonic nanocavities confine light tightly, but their broad linewidths make it difficult to resolve the Raman sidebands. Coupling the plasmonic mode to a narrow dielectric cavity resonance improves the spectral selectivity~\cite{Yu2026MoleculeLight}. The resulting resonances can enhance the intracavity pump field and selectively boost Stokes scattering over anti-Stokes damping~\cite{Shlesinger2021,Shlesinger2023}. In addition, coupling $N$ identical molecules to a shared plasmonic mode produces a $\sqrt{N}$-enhanced collective interaction that reduces the drive intensity required for strong vibrational excitation~\cite{Zhang2020}. These features have recently motivated a proposal for a mid-infrared molecular phonon laser at $20\,\mathrm{THz}$ in a hybrid optical--plasmonic cavity~\cite{Yin2026}. Nonreciprocal entanglement~\cite{Berinyuy2025NonreciprocalEntanglement} and synthetic gauge fields~\cite{Berinyuy2026DarkMode} have also been explored in molecular optomechanics. In a hybrid cavity, the optical and plasmonic modes generally differ greatly in linewidth and in their coupling to the incident field. One input can then drive the vibration above threshold while the other remains below it, even if the two transmission coefficients are equal. How can we distinguish the contribution of nonreciprocity from this difference in pump injection?

Here we propose a molecular phonon laser in which a lossy cavity provides a second path for light to reach the nanogap. The loop phase controls interference with the direct path and hence the direction of enhanced pump transfer. At auxiliary resonance, the transmission contrast determines the relative change in the threshold ratio. We show that this ratio also connects the nonlinear phonon statistics of the two inputs. By tuning the relative phase of two control fields, we can interchange the input that drives the vibration above threshold without changing the signal power or applying a magnetic bias.

\section{Theoretical model}\label{sec:model}
\begin{figure*}[tbp]
\centering
\includegraphics[width=.79\textwidth]{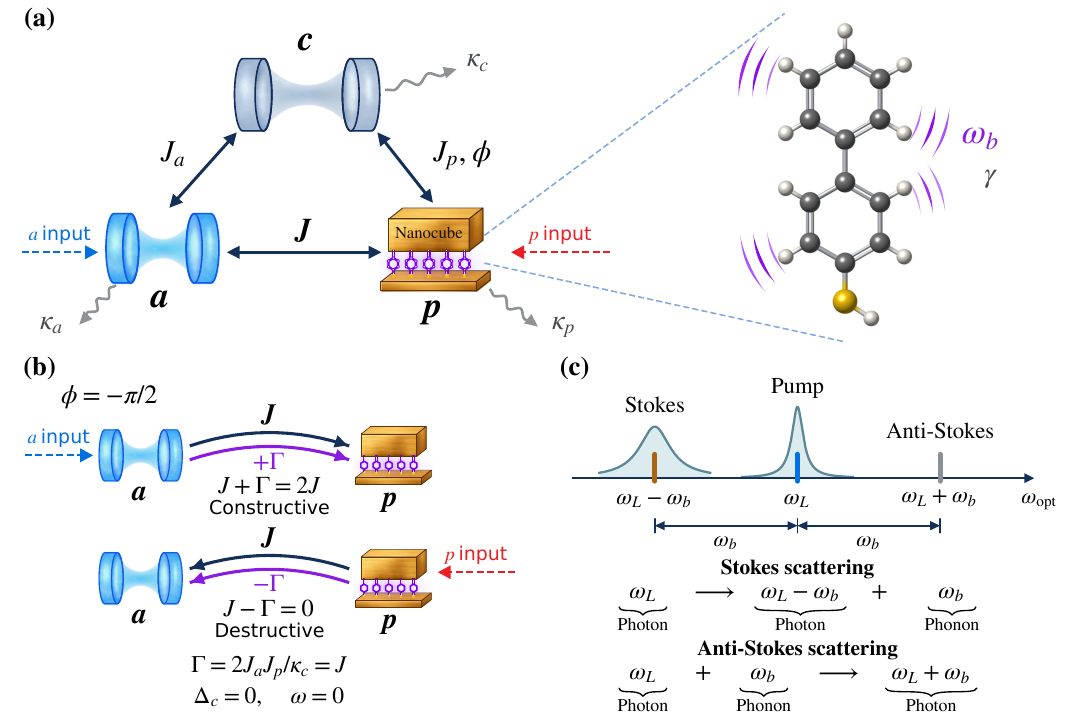}
\caption{Coupling scheme and mechanism of molecular phonon amplification. (a) Optical modes $a$, $p$, and $c$ form a closed coupling loop, and molecular vibrations couple to the plasmonic mode $p$. Optical losses satisfy $\kappa_a\ll\kappa_p,\kappa_c$, and $\gamma$ denotes the mechanical damping rate. The inset shows biphenyl-4-thiol as an example of a Raman-active molecule in the nanogap~\cite{Jakob2025}. Dashed arrows denote the two separately applied drives. (b) At the pump frequency ($\omega=0$), $\phi=-\pi/2$ and $\Delta_c=0$ make the direct pathway and the pathway mediated by the auxiliary cavity reinforce $a\to p$ transfer and suppress $p\to a$ transfer. When their coupling magnitudes are equal, $\Gamma=2J_aJ_p/\kappa_c=J$, the directional coupling amplitudes are $2J$ and zero, respectively. (c) Stokes and anti-Stokes scattering create and annihilate vibrational quanta, respectively. Schematic optical-resonance profiles illustrate pump buildup near $\omega_L$ and enhanced Stokes scattering near $\omega_L-\omega_b$. The axis $\omega_{\mathrm{opt}}$ denotes the absolute optical frequency.}
\label{fig:system}
\end{figure*}

As illustrated in Fig.~\ref{fig:system}(a), we consider a hybrid optical--plasmonic system consisting of an optical cavity $a$, a plasmonic nanocavity $p$, and a lossy auxiliary cavity $c$. The optical cavity and the plasmonic nanocavity are coupled both directly and indirectly through the auxiliary cavity. The plasmonic nanocavity consists of a metallic nanocube separated from a metal surface by a molecular layer. The optical field is strongly confined within the nanogap, forming a plasmonic hotspot. Molecular vibrations modulate the resonance frequency of the plasmonic nanocavity, giving rise to the optomechanical interaction~\cite{Jakob2025,Yin2026,SchmidtSERS2017}. Interference between the two optical coupling paths controls the pump field in the plasmonic mode.

For $N$ molecular vibrations with identical frequencies $\omega_b$, damping rates $\gamma$, and single-photon coupling strengths $g_0$, the plasmonic field couples to the symmetric collective mode~\cite{Yin2026}
\begin{equation}
B=\frac{1}{\sqrt N}\sum_{j=1}^{N}b_j,\qquad g_N=\sqrt N g_0.
\label{eq:collective}
\end{equation}
Here $b_j$ annihilates a vibrational quantum in the $j$th molecule. The orthogonal vibrational modes decouple from $p$. In a frame rotating at the pump frequency $\omega_L$, the Hamiltonian is
\begin{align}
H/\hbar={}&-\Delta_a a^\dagger a-\Delta_p p^\dagger p-\Delta_c c^\dagger c
+\omega_b B^\dagger B\nonumber\\
&-g_Np^\dagger p(B+B^\dagger)+J(a^\dagger p+p^\dagger a)\nonumber\\
&+\big[J_a c^\dagger a+J_p e^{i\phi}c^\dagger p+\hc\big]\nonumber\\
&+i(\varepsilon_a a^\dagger-\varepsilon_a^*a)
+i(\varepsilon_p p^\dagger-\varepsilon_p^*p).
\label{eq:H}
\end{align}
The operators $a$, $p$, and $c$ annihilate photons in the optical, plasmonic, and auxiliary modes, respectively. The coherent drive amplitudes are $\varepsilon_a$ and $\varepsilon_p$. The detunings are $\Delta_j=\omega_L-\omega_j$, where $\omega_j$ includes the frequency shifts caused by the control fields described below. The couplings $J$, $J_a$, and $J_p$ connect $a$ to $p$, $a$ to $c$, and $p$ to $c$, respectively. H.c. denotes the Hermitian conjugate. The optomechanical term couples the plasmonic photon number to the collective molecular displacement. We choose positive coupling magnitudes and assign the phase accumulated around $a\to p\to c\to a$ to the $p$--$c$ coupling. Redefining the individual mode phases makes the other two couplings real but cannot remove this accumulated phase. The resulting loop phase $\phi$ is gauge invariant~\cite{Xu2015Circulator,Xu2020Synthetic}.

Frequency conversion allows control of optical coupling phases~\cite{Fang2012,Tzuang2014,Schmidt2015}. We control the loop phase through the weaker $a$--$c$ link using two fields coupled through an off-resonant intermediate mode. Rephasing $c$ gives the coupling convention $J_pe^{i\phi}$ in Eq.~\eqref{eq:H}. Two virtual frequency-conversion steps preserve the signal frequency while retaining the relative control phase. The control fields fix $\phi$ independently of the incident pump phase and remain unchanged when the excitation port is switched. Appendix~\ref{app:phaseimplementation} derives the coupling and its associated frequency shifts and loss corrections.

We compare separate excitation through $a$ and $p$ at the same incident signal power $P_{\mathrm{in}}\equiv P$ and with identical cavity parameters, coupling strengths, and loop phase. For the driven mode $s\in\{a,p\}$, $|\varepsilon_s|^2=\kappa_{s,\mathrm{ex}}P/(\hbar\omega_L)$, where $\kappa_{s,\mathrm{ex}}$ is the external cavity decay rate. The total cavity decay rate is $\kappa_j=\kappa_{j,\mathrm{ex}}+\kappa_{j,0}$, with intrinsic cavity decay rate $\kappa_{j,0}$. The rates $\kappa_j$ and $\gamma$ describe energy decay, while the corresponding amplitude decay rates are $\kappa_j/2$ and $\gamma/2$.

The quantum Langevin equations are
\begin{subequations}\label{eq:motion}
\begin{align}
\dot a={}&(i\Delta_a-\kappa_a/2)a-iJp-iJ_ac
+\varepsilon_a+\sqrt{\kappa_a}a_{\mathrm{in}},\\
\dot p={}&(i\Delta_p-\kappa_p/2)p-iJa-iJ_pe^{-i\phi}c\nonumber\\
&+ig_Np(B+B^\dagger)+\varepsilon_p+\sqrt{\kappa_p}p_{\mathrm{in}},\\
\dot c={}&(i\Delta_c-\kappa_c/2)c-iJ_aa-iJ_pe^{i\phi}p
+\sqrt{\kappa_c}c_{\mathrm{in}},\\
\dot B={}&-(i\omega_b+\gamma/2)B+ig_Np^\dagger p
+\sqrt\gamma B_{\mathrm{in}}.
\end{align}
\end{subequations}
The reservoir inputs describe independent, zero-mean Markovian noise. The vibrational bath has thermal occupation $n_{\mathrm{th}}$. For independent molecular baths at the same temperature, $B_{\mathrm{in}}=N^{-1/2}\sum_j b_{j,\mathrm{in}}$, where $b_{j,\mathrm{in}}$ is the bath input of molecule $j$. Each optical noise includes external and intrinsic loss channels, while $\varepsilon_s$ accounts for the coherent drive. We determine the phonon laser threshold from the semiclassical stationary state and its mechanical stability. Factorizing averages of operator products and denoting stationary averages by bars gives
\begin{align}
\bar B&=\frac{ig_N|\bar p|^2}{\gamma/2+i\omega_b},\nonumber\\
\widetilde\Delta_p&=\Delta_p+
\frac{2g_N^2\omega_b|\bar p|^2}{\omega_b^2+\gamma^2/4}.
\label{eq:staticshift}
\end{align}
The mean molecular displacement shifts the plasmonic detuning. The stationary optical fields are solved self-consistently with this shift.

With Fourier convention $e^{-i\omega t}$, define
\begin{align}
z_j(\omega)&=\kappa_j/2-i(\widetilde\Delta_j+\omega),\nonumber\\
U(\omega)&=z_a(\omega)z_c(\omega)+J_a^2,\nonumber\\
D(\omega)&=z_p(\omega)U(\omega)+J^2z_c(\omega)
+J_p^2z_a(\omega)\nonumber\\
&\quad-2iJJ_aJ_p\cos\phi.
\label{eq:responsefunctions}
\end{align}
Here $\widetilde\Delta_a=\Delta_a$, $\widetilde\Delta_c=\Delta_c$, and $\omega$ is measured relative to the pump frequency. The functions $D$ and $U$ are the determinant and the cofactor associated with mode $p$ of the matrix $\boldsymbol M(\omega)$ defined in Appendix~\ref{app:gain}. The stationary plasmonic field is $\bar p_s$, and the photon number of this coherent pump field is $n_{p,s}=|\bar p_s|^2$:
\begin{align}
\bar p_s&=\frac{U(0)\varepsilon_p-L_a\varepsilon_a}{D_s(0)},\nonumber\\
n_{p,s}=|\bar p_s|^2&=\frac{\kappa_{s,\mathrm{ex}}P}{\hbar\omega_L}
\left|\frac{L_s}{D_s(0)}\right|^2,
\label{eq:population}
\end{align}
where $L_a=iJz_c(0)+J_aJ_pe^{-i\phi}$ and $L_p=U(0)$. The denominator $D_s$ contains the self-consistent detuning for the separately driven state. The two terms in $L_a$ describe the direct path $a\to p$ and the path through $c$. Their interference controls the pump photon number in $p$.

Writing the auxiliary field in terms of $a$ and $p$, with the auxiliary-cavity response function $\chi_c(\omega)=z_c^{-1}(\omega)$, gives the directional coupling amplitudes
\begin{align}
\mathcal J_{a\to p}(\omega)&=J-iJ_aJ_pe^{-i\phi}\chi_c(\omega),\nonumber\\
\mathcal J_{p\to a}(\omega)&=J-iJ_aJ_pe^{i\phi}\chi_c(\omega).
\label{eq:directional}
\end{align}
The Hamiltonian couplings $J_a$ and $J_p$ coherently connect $a$ and $p$ to the lossy mode $c$, which provides a common decay channel for the two modes. At the pump frequency ($\omega=0$) and $\Delta_c=0$, this channel mediates an effective dissipative coupling rate $\Gamma=2J_aJ_p/\kappa_c$. Away from auxiliary resonance, the mediated interaction contains both coherent and dissipative components through the complex response $\chi_c(\omega)$. The two paths give $|\mathcal J_{a\to p}(0)|^2=J^2+\Gamma^2-2J\Gamma\sin\phi$, with the opposite interference term for $p\to a$ transfer. Auxiliary loss provides a common phase lag, whereas the loop phase enters with opposite signs in the two directions. For $\phi=-\pi/2$, the $a\to p$ and $p\to a$ coupling amplitudes are $J+\Gamma$ and $J-\Gamma$. As illustrated in Fig.~\ref{fig:system}(b), equal coupling magnitudes, $\Gamma=J$, give $2J$ for $a\to p$ and zero for $p\to a$. Related coherent--dissipative interference produces directionality in Ref.~\cite{Li2025}. Omitting the static shift of the plasmonic detuning, we obtain the normalized transmission contrast at $\Delta_c=0$:
\begin{equation}
C_T=\frac{T_{a\to p}-T_{p\to a}}{T_{a\to p}+T_{p\to a}}
=-\frac{2\rho\sin\phi}{1+\rho^2},\qquad \rho=\Gamma/J.
\label{eq:contrast}
\end{equation}
The power transmission coefficients $T_{a\to p}$ and $T_{p\to a}$ are derived in Appendix~\ref{app:gain}. The contrast measures the asymmetry between the two external-port transmissions. Mechanical gain also depends on the pump photon number in $p$ and the imbalance between Stokes and anti-Stokes scattering.

To connect optical injection with the phonon laser threshold, we expand $o=\bar o_s+\delta o$ for $o=a,p,c,B$ and retain terms linear in the fluctuations. With the complex linearized coupling $\mathcal G_s=g_N\bar p_s$, the plasmonic and vibrational equations become
\begin{align}
\delta\dot p={}&(i\widetilde\Delta_{p,s}-\kappa_p/2)\delta p-iJ\delta a
-iJ_pe^{-i\phi}\delta c\nonumber\\
&+i\mathcal G_s(\delta B+\delta B^\dagger)+\sqrt{\kappa_p}p_{\mathrm{in}},\nonumber\\
\delta\dot B={}&-(i\omega_b+\gamma/2)\delta B\nonumber\\
&+i(\mathcal G_s^*\delta p+\mathcal G_s\delta p^\dagger)
+\sqrt\gamma B_{\mathrm{in}}.
\label{eq:linearized}
\end{align}
Solving the coupled optical fluctuation equations gives
\begin{align}
\delta p(\omega)&=i\mathcal G_s\chi_{pp,s}(\omega)X_B(\omega)
+\delta p_{\mathrm n}(\omega),\nonumber\\
\chi_{pp,s}(\omega)&=\frac{U(\omega)}{D_s(\omega)}.
\label{eq:chipp}
\end{align}
The optical susceptibility $\chi_{pp,s}(\omega)$ relates a perturbation applied to $p$ to the resulting field change in that mode, including its coupling to $a$ and $c$. In Eq.~\eqref{eq:chipp}, this perturbation is produced by the molecular displacement fluctuation $X_B=\delta B+\delta B^\dagger$. The term $\delta p_{\mathrm n}$ contains the optical noise. At $\omega=\pm\omega_b$, we retain the complete coupled optical response, including the $p$--$c$ hybridized resonances.

Stokes scattering produces a photon at $\omega_L-\omega_b$ and creates a vibrational quantum. Anti-Stokes scattering produces a photon at $\omega_L+\omega_b$ and removes one, as shown in Fig.~\ref{fig:system}(c). These processes amplify and damp the vibration, respectively~\cite{Dezfouli2017}. If the optical response varies little across the light-induced vibrational frequency shift and effective linewidth, their imbalance can be evaluated at $\omega=\pm\omega_b$. The resulting mechanical gain is~\cite{Aspelmeyer2014}
\begin{align}
G_s^{\mathrm{an}}
&=2g_N^2n_{p,s}\operatorname{Re}\!\left[
\frac{U(-\omega_b)}{D_s(-\omega_b)}
-\frac{U(\omega_b)}{D_s(\omega_b)}\right]\nonumber\\
&=\frac{\kappa_{s,\mathrm{ex}}P}{\hbar\omega_L}
\left|\frac{L_s}{D_s(0)}\right|^2\mathcal K_s,
\label{eq:analyticalgain}
\end{align}
where $\mathcal K_s=2g_N^2\operatorname{Re}[\chi_{pp,s}(-\omega_b)-\chi_{pp,s}(\omega_b)]$ is the mechanical gain per intracavity pump photon. The factorization $G_s^{\mathrm{an}}=n_{p,s}\mathcal K_s$ separates pump buildup in $p$ from the gain per photon provided by the Stokes--anti-Stokes imbalance. The poles of $\chi_{pp,s}$ are complex optical resonance frequencies: their real parts specify resonance positions, and their imaginary parts determine decay rates.

The effective mechanical damping rate is $\gamma-G_s^{\mathrm{an}}$, and the amplitude growth rate is $(G_s^{\mathrm{an}}-\gamma)/2$. The semiclassical phonon laser threshold is reached when mechanical gain compensates intrinsic mechanical damping~\cite{Grudinin2010,Yin2026}. Using the optical response evaluated at $\widetilde\Delta_p=\Delta_p$, denoted by $(0)$, gives
\begin{equation}
P_{\mathrm{th},s}^{\mathrm{an}}=
\frac{\hbar\omega_L\gamma}{\kappa_{s,\mathrm{ex}}\mathcal K^{(0)}}
\left|\frac{D^{(0)}(0)}{L_s}\right|^2.
\label{eq:analyticalthreshold}
\end{equation}
A finite threshold requires $\mathcal K^{(0)}>0$ and $L_s\ne0$.

Using the self-consistent stationary fields, we calculate numerical gain and thresholds from the eigenvalue $\lambda_{m,s}$ associated with the mechanical mode of the full linearized system. This eigenvalue is connected continuously to $-\gamma/2-i\omega_b$ at zero optomechanical coupling. The mechanical gain is
\begin{equation}
G_s=\gamma+2\operatorname{Re}\lambda_{m,s}.
\label{eq:gain}
\end{equation}
The stationary branch is continued from zero power as $P$ increases, and the onset of mechanical instability at $\operatorname{Re}\lambda_{m,s}=0$ defines the threshold. Above threshold, the gain describes linear growth of fluctuations around this stationary solution. Appendix~\ref{app:gain} gives the stationary equation and stability calculation.

Define the squared linearized coupling $X_s=|\mathcal G_s|^2=g_N^2n_{p,s}$. At a given $X_s$, the static shift of the plasmonic detuning and mechanical stability equations are identical for the two separately driven configurations. For the same system parameters, both inputs therefore reach the same critical $X_{\mathrm{th}}$ when the mechanical mode becomes unstable first. The ratio of their finite thresholds is
\begin{equation}
R_{\mathrm{th}}\equiv\frac{P_{\mathrm{th},p}}{P_{\mathrm{th},a}}
=\frac{\kappa_{a,\mathrm{ex}}|L_a|^2}
{\kappa_{p,\mathrm{ex}}|U(0)|^2}.
\label{eq:thresholdratio}
\end{equation}
The shared critical value $X_{\mathrm{th}}$ and determinant $D(0;X_{\mathrm{th}})$ cancel from this ratio. At fixed cavity decay rates, the incident-power thresholds scale inversely with the respective external decay rates. Thus $R_{\mathrm{th}}>1$ permits a power interval $P_{\mathrm{th},a}<P<P_{\mathrm{th},p}$ in which only excitation through $a$ exceeds threshold. The individual threshold powers still depend on the coupled optical response at the pump and scattering frequencies. Appendix~\ref{app:gain} gives the phase conditions for this interval.

To characterize phonon statistics at finite drive, we evaluate the stationary density operator $\varrho$ of the nonlinear master equation
\begin{align}
\dot\varrho={}&-\frac{i}{\hbar}[H,\varrho]+\sum_{j=a,p,c}\kappa_j\mathcal D[j]\varrho\nonumber\\
&+\gamma(n_{\mathrm{th}}+1)\mathcal D[B]\varrho
+\gamma n_{\mathrm{th}}\mathcal D[B^\dagger]\varrho,
\label{eq:masterstatistics}
\end{align}
where $\mathcal D[L]\varrho=L\varrho L^\dagger-\tfrac12\{L^\dagger L,\varrho\}$ and $n_{\mathrm{th}}=[\exp(\hbar\omega_b/k_BT)-1]^{-1}$, with $k_B$ the Boltzmann constant and $T$ the vibrational bath temperature. We assume independent optical vacuum reservoirs with flat spectra across the hybridized resonances, so each cavity retains its local Lindblad loss term. The mean occupation and equal-time second-order correlation of the collective vibration are
\begin{equation}
n_b=\langle B^\dagger B\rangle,\qquad
g_b^{(2)}(0)=\frac{\langle B^\dagger B^\dagger BB\rangle}{n_b^2}.
\label{eq:phononstatistics}
\end{equation}
Thermal phonons have $g_b^{(2)}(0)=2$, while unity is the coherent-state value~\cite{Yin2026,Cao2026Feedback}. We solve the master equation in a coherently displaced optical basis, retaining the nonlinear Raman interaction. Appendix~\ref{app:quantumbenchmark} specifies the finite basis used for the phonon statistics.

\section{Results and discussion}\label{sec:results}
\subsection{Optical interference and the phonon laser threshold}\label{sec:nonrec}

\begin{figure*}[tbp]
\centering
\includegraphics[width=.94\textwidth]{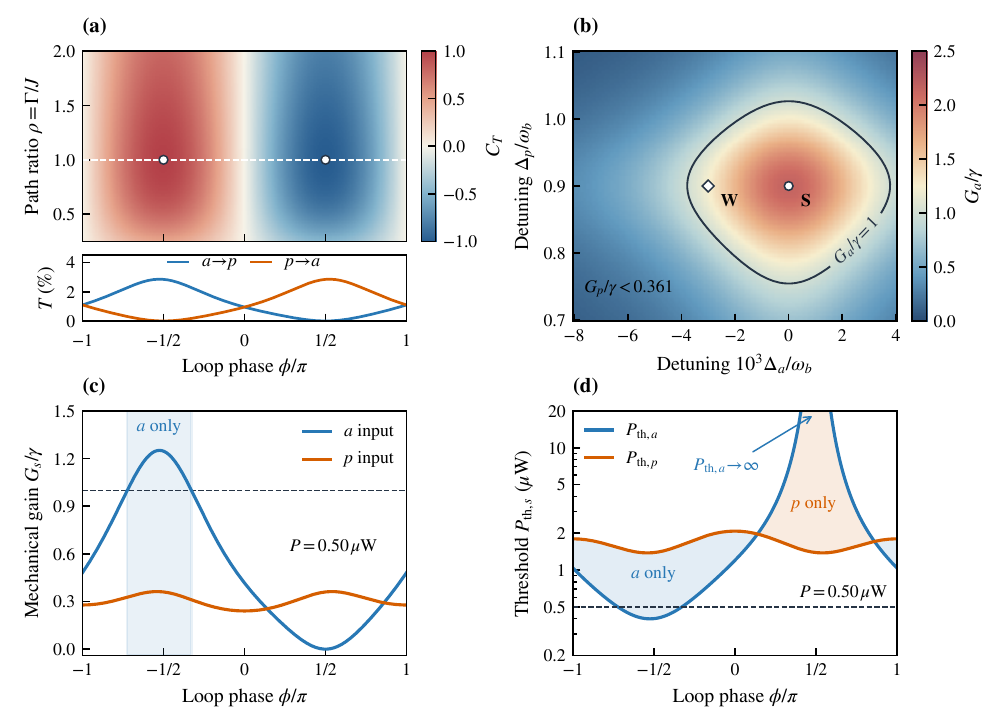}
\caption{Phase-controlled optical transmission and phonon laser thresholds. (a) Transmission contrast $C_T$ versus loop phase and coupling ratio $\rho=\Gamma/J$. The lower traces show $T_{a\to p}$ and $T_{p\to a}$ at $\rho=1$. (b) Gain $G_a/\gamma$ versus cavity detunings for $\phi=-\pi/2$. The contour marks $G_a=\gamma$, the diamond denotes the reference working point W ($\Delta_a=-3\times10^{-3}\omega_b$, $\Delta_p=0.9\omega_b$), and the circle marks the resonant operating point S ($\Delta_a=0$, $\Delta_p=0.9\omega_b$). $G_p<\gamma$ throughout the displayed domain. (c) Gains under separate $a$ and $p$ excitation versus phase at W. Blue shading marks the interval where only $a$ excitation exceeds threshold. (d) Corresponding threshold powers at W. The blue and orange regions indicate where only $a$ or only $p$ excitation exceeds threshold, respectively. Horizontal dashed lines mark $G_s=\gamma$ in (c) and $P=0.50\,\mu\mathrm W$ in (d). We use $N=1000$, $\Delta_c=0$, $\rho=1$ unless varied, and $P=0.50\,\mu\mathrm W$ in (b,c). Other parameters are given in Sec.~\ref{sec:nonrec}.}
\label{fig:phase}
\end{figure*}
The optical field in the nanogap determines how strongly the molecules are driven. Mechanical amplification also requires Stokes scattering to dominate over anti-Stokes scattering. We consider a molecular vibration at $\omega_b/2\pi=20\,\mathrm{THz}$ and an optical pump at $\omega_L/2\pi=460\,\mathrm{THz}$, with $g_0/2\pi=70\,\mathrm{GHz}$~\cite{Roelli2016,Yin2026}. We use bare quality factors of approximately $10^4$ and $100$ for the optical and plasmonic modes, respectively, following the model of Ref.~\cite{Yin2026}. We take the energy decay rates to be $\kappa_a/2\pi=46\,\mathrm{GHz}$, $\kappa_p/2\pi=\kappa_c/2\pi=4.6\,\mathrm{THz}$, and $\gamma/2\pi=10\,\mathrm{GHz}$, comparable to the vibrational damping scales in Refs.~\cite{Zhang2020,Yin2026}, with equal intrinsic and external losses for each input mode. We tune the auxiliary cavity to the pump, $\Delta_c=0$, and choose $J_p/2\pi=6\,\mathrm{THz}$ to bring the lower hybrid resonance close to the Stokes sideband. With $J_a/2\pi=330\,\mathrm{GHz}$, matching the two paths gives $J=\Gamma=2J_aJ_p/\kappa_c$, or $J/2\pi\simeq0.86\,\mathrm{THz}$. Unless otherwise specified, we use $N=1000$, $P=0.50\,\mu\mathrm W$, and $\rho=1$ at the reference point W, where $\Delta_a=-0.003\omega_b$ and $\Delta_p=0.9\omega_b$, and vary $\rho$ by changing $J$ at fixed $\Gamma$.

At $\phi=-\pi/2$, a pump incident on $a$ reaches $p$ along two paths whose amplitudes add, whereas for the reverse process the amplitudes subtract so that matching the paths cancels transfer from $p$ to $a$. As shown in Fig.~\ref{fig:phase}(a), changing the sign of the phase interchanges the two directions, shifting the transmission contrast from $+1$ to $-1$ through zero at the reciprocal phase $\phi=0$. The mechanical gain depends also on where the pump and its Raman sidebands lie relative to the optical resonances. The narrow optical mode enhances the pump field near $\Delta_a=0$, while varying $\Delta_p$ shifts the lower hybrid resonance through the Stokes sideband; the two enhancements overlap in the region of large gain in Fig.~\ref{fig:phase}(b). At W and $\phi=-\pi/2$, the pump lies within the narrow resonance and the Stokes contribution to the gain exceeds the anti-Stokes contribution by about two orders of magnitude. Under these conditions, Figs.~\ref{fig:phase}(c) and \ref{fig:phase}(d) show that the threshold is $0.40\,\mu\mathrm W$ for excitation through $a$ and $1.39\,\mu\mathrm W$ for excitation through $p$. At the reference power, only the optical input overcomes the vibrational damping over a finite phase interval around $-\pi/2$, whereas both inputs remain below threshold at the reciprocal phases $0$ and $\pi$. Reversing the phase to $+\pi/2$ blocks the pump from $a$, yet direct excitation through $p$ still requires more power than is available at W.

\begin{figure}[tbp]
\centering
\includegraphics[width=.94\textwidth]{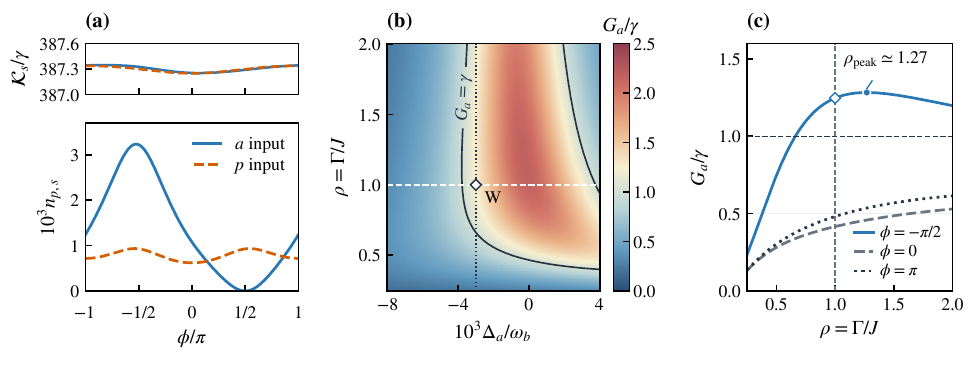}
\caption{Intracavity pump photon number and mechanical gain. (a) Pump photon numbers $n_{p,s}$ in mode $p$ (lower) and normalized mechanical gain per pump photon $\mathcal K_s/\gamma$ (upper) versus phase under separate $a$ and $p$ excitation at W and $\rho=1$. The upper traces nearly overlap. (b) Gain $G_a/\gamma$ versus $\Delta_a/\omega_b$ and $\rho$ for $\phi=-\pi/2$ and $\Delta_p=0.9\omega_b$. The contour marks $G_a=\gamma$. The horizontal dashed guide marks $\rho=1$. The vertical dotted guide marks the W detuning and corresponds to the $\phi=-\pi/2$ cut shown in (c). (c) Gain versus $\rho$ at W for the indicated phases. The horizontal dashed line marks $G_a=\gamma$, the diamond marks $\rho=1$, and the blue circle marks the maximum of the $\phi=-\pi/2$ curve. The reference detunings are $\Delta_a=-3\times10^{-3}\omega_b$ and $\Delta_p=0.9\omega_b$. All panels use $P=0.50\,\mu\mathrm W$ and $N=1000$. Other parameters are as in Fig.~\ref{fig:phase}.}
\label{fig:injection}
\end{figure}

Why does pumping the optical cavity excite the molecules more efficiently than pumping the plasmonic mode directly? The mechanical gain $G_s^{\mathrm{an}}=n_{p,s}\mathcal K_s$ separates the number of pump photons in the nanogap from the gain supplied by each photon. In Fig.~\ref{fig:injection}(a), the two curves for $\mathcal K_s$ nearly coincide, whereas the pump populations differ markedly. At equal incident powers the drive amplitude on $a$ is ten times smaller than that on $p$. At $\phi=-\pi/2$ and $J=\Gamma$, however, cancellation of the return path from $p$ leaves the optical field $\bar a=\varepsilon_a/[z_a(0)+J_a^2/z_c(0)]$. The pump builds up in this narrow resonance, and the two paths deliver the enhanced field to $p$ in phase. The nanogap thus contains more pump photons than under direct excitation.

Resonant buildup can favor the optical input even when transmission is reciprocal. At W, $R_{\mathrm{th}}(0)=R_{\mathrm{th}}(\pi)\simeq1.73$. To isolate the contribution of nonreciprocity, we compare this ratio at different loop phases with all other parameters fixed. At auxiliary resonance only $|L_a|^2$ in Eq.~\eqref{eq:thresholdratio} depends on $\phi$. When the same mechanical instability sets both thresholds, Eq.~\eqref{eq:contrast} gives
\begin{equation}
\frac{R_{\mathrm{th}}(\phi)}{R_{\mathrm{th}}(0)}
=1-\frac{2\rho\sin\phi}{1+\rho^2}=1+C_T(\phi).
\label{eq:thresholdcontrast}\end{equation}
The transmission contrast therefore measures the fractional change in the threshold ratio from its reciprocal value. For matched paths, constructive interference at $-\pi/2$ doubles the ratio to $3.47$. At $+\pi/2$, $L_a=0$ and the threshold for excitation through $a$ diverges, giving $R_{\mathrm{th}}\to0$. Increasing the intrinsic plasmonic loss or the vibrational damping raises the power required for both inputs, whereas their ratio remains unchanged for fixed external coupling rates and auxiliary parameters because the critical population in $p$ is common to both inputs, as illustrated in Appendix~\ref{app:gain}.

The phase that gives the greatest port selectivity need not give the lowest threshold. Within the detuning range of Fig.~\ref{fig:phase}(b), the minimum threshold for $a$ excitation is lower at the reciprocal phase $\pi$ than at $-\pi/2$, as shown in Appendix~\ref{app:gain}. The same distinction is apparent in Figs.~\ref{fig:injection}(b) and \ref{fig:injection}(c) when the relative strengths of the two paths are varied. At W and $\phi=-\pi/2$, the gain peaks near $\rho=1.27$. As $\rho$ increases, the direct coupling $J$ decreases, weakening transfer along that path. At the same time, the narrow resonance moves closer to the pump and its linewidth decreases. The resulting buildup initially outweighs the reduction in transfer, so the gain continues to rise even as the transmission contrast falls.

\begin{figure}[tbp]
\centering
\includegraphics[width=.94\textwidth]{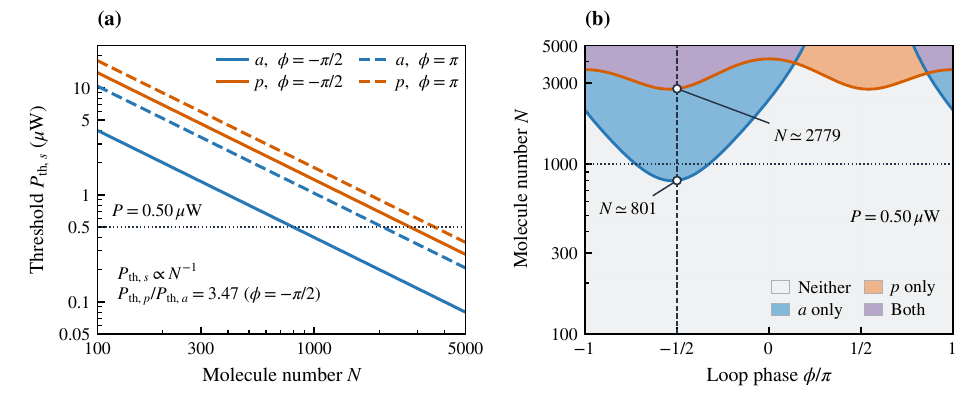}
\caption{Collective reduction of semiclassical phonon laser thresholds. (a) Threshold powers versus molecule number $N$. Blue and orange curves denote $a$ and $p$ excitation, respectively. Solid and dashed curves denote $\phi=-\pi/2$ and $\phi=\pi$. The dotted line marks $P=0.50\,\mu\mathrm W$. (b) Regions above threshold versus $N$ and $\phi$ at this power. Colored boundaries satisfy $P_{\mathrm{th},s}=P$. Labels $a$ only and $p$ only refer to the corresponding separately driven configuration. Both and neither indicate that both or neither configuration exceeds threshold. The dotted horizontal and dashed vertical guides mark $N=1000$ and $\phi=-\pi/2$, respectively. Circles mark the two threshold crossings at $\phi=-\pi/2$. We use $\rho=1$ at the reference working point W ($\Delta_a=-3\times10^{-3}\omega_b$ and $\Delta_p=0.9\omega_b$). Other parameters are as in Fig.~\ref{fig:phase}.}
\label{fig:collective}
\end{figure}

A complementary way to reduce the threshold is to increase the number of molecules sharing the nanogap. For identical vibrations the collective coupling grows as $\sqrt{N}$, while the static frequency shift and the mechanical stability eigenvalues depend on $N$ through $X_s=g_N^2n_{p,s}$. Reaching the same critical $X_{\mathrm{th}}$ therefore requires fewer pump photons in inverse proportion to $N$. Since the optical response at threshold is unchanged, both incident powers follow the same scaling,
\begin{equation}
P_{\mathrm{th},s}(N)=\frac{N_0}{N}P_{\mathrm{th},s}(N_0),\qquad N_0=1000.
\label{eq:Nscaling}
\end{equation}
As shown in Fig.~\ref{fig:collective}(a), both thresholds fall together while leaving their ratio unchanged. At a fixed incident power this can limit the range of molecule numbers for which the pump selects a single port. At $\phi=-\pi/2$, the threshold for $a$ excitation falls below the incident power first, and as more molecules participate, direct $p$ excitation also drives the vibration above threshold, as seen in Fig.~\ref{fig:collective}(b). At $+\pi/2$, by contrast, the two paths from $a$ to $p$ cancel for any $N$, so only the plasmonic input can reach threshold.

\subsection{Phonon statistics and phase control of the excitation port}\label{sec:statistics}

\begin{figure*}[tbp]
\centering
\includegraphics[width=.94\textwidth]{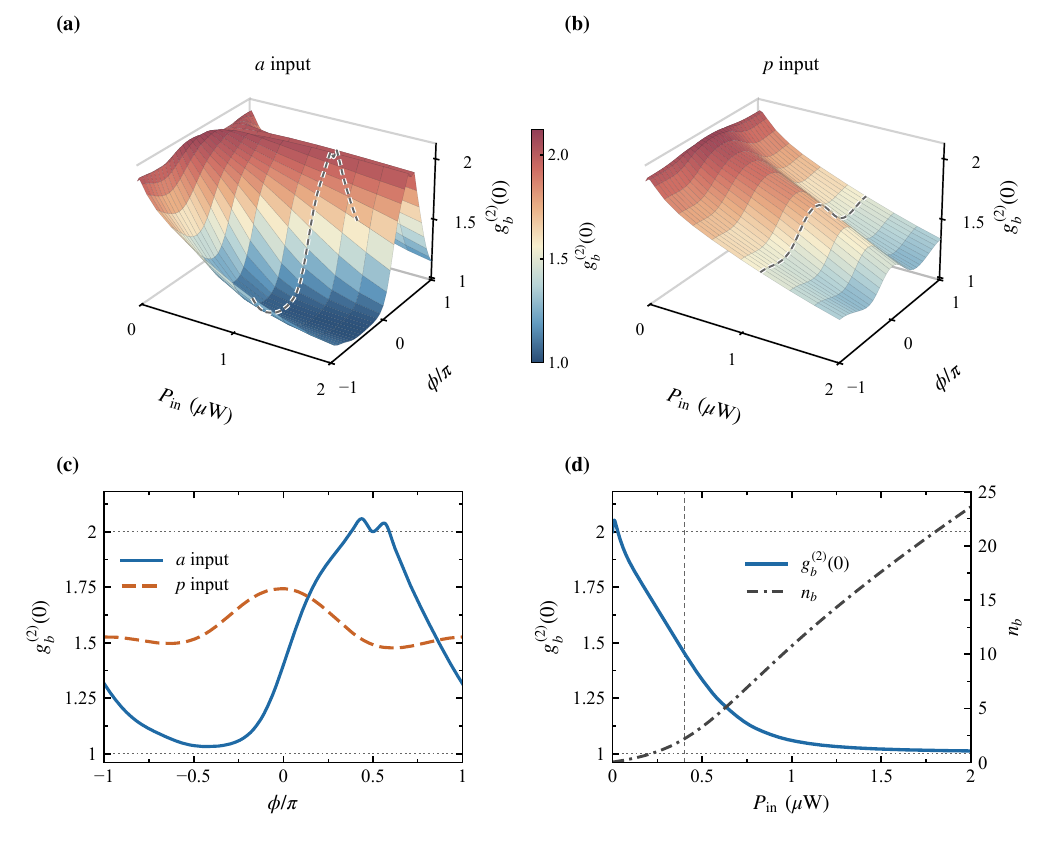}
\caption{Phase-controlled phonon statistics at $T=300\,\mathrm K$. (a,b) Equal-time second-order correlation $g_b^{(2)}(0)$ versus incident power $P_{\mathrm{in}}$ and loop phase for separate $a$ and $p$ excitation, respectively. The surfaces share the vertical and color scales. Gray dashed traces mark $P_{\mathrm{in}}=1.2\,\mu\mathrm W$. (c) Phase dependence for the two inputs at this power, corresponding to the marked traces. (d) Correlation $g_b^{(2)}(0)$ (blue solid, left axis) and mean phonon occupation $n_b$ (dark gray dash-dotted, right axis) versus power for $a$ excitation at $\phi=-\pi/2$. Horizontal reference lines in (c,d) indicate $g_b^{(2)}(0)=1$ and 2. The vertical dashed line in (d) marks the semiclassical threshold $P_{\mathrm{th},a}\simeq0.40\,\mu\mathrm W$. All panels use the reference detunings W, $N=1000$, and $\rho=1$.}
\label{fig:statistics}
\end{figure*}

For a given loop phase, the two inputs reach threshold at the same pump population in the nanogap. Rescaling the incident power by the threshold ratio $R_{\mathrm{th}}$ also reproduces the phonon statistics through the other port, even when the Raman response becomes nonlinear. To see why, recall that only the plasmonic mode $p$ couples directly to the vibration. In the nonlinear master equation~\eqref{eq:masterstatistics} with optical vacuum reservoirs, displacing the linear modes $a$ and $c$ transfers the incident drive to $p$ without changing the Raman interaction. The input port then enters only through the complex amplitude of the effective drive, whose phase can be removed by a common rotation of the optical fields. At fixed $\phi$, the two inputs produce the same drive magnitude when $P_p=R_{\mathrm{th}}P_a$. Thus, whenever both thresholds are finite, equal multiples of the respective thresholds give identical $n_b$ and $g_b^{(2)}(0)$, as derived in Eq.~\eqref{eq:statmap} of Appendix~\ref{app:quantumbenchmark}.

At equal incident powers, however, the fields in the nanogap can differ considerably. At W and $300\,\mathrm K$, Figs.~\ref{fig:statistics}(a)--\ref{fig:statistics}(c) show that constructive interference near $\phi=-\pi/2$ suppresses phonon bunching more strongly for $a$ excitation than for direct $p$ excitation. Near $+\pi/2$, the field reaching the nanogap from $a$ becomes so weak that the phonons remain strongly bunched, with a small excess above the thermal value appearing close to cancellation in Fig.~\ref{fig:statistics}(c), where rare multiphonon Raman events enhance the relative phonon-number fluctuations. At exact cancellation the molecules are decoupled from the incident pump and $g_b^{(2)}(0)=2$. As shown in Fig.~\ref{fig:statistics}(d), the suppression of bunching with increasing power is gradual: at the semiclassical threshold for $a$ excitation, $g_b^{(2)}(0)$ is still about $1.45$, whereas at $P=2\,\mu\mathrm W$ the mean occupation of the collective vibration reaches about $24$ phonons and $g_b^{(2)}(0)$ approaches unity. Together, the growth of the vibrational population and the reduction in its relative fluctuations give a statistical signature of phonon laser operation at $300\,\mathrm K$.

Why does the plasmonic input remain below threshold at W when the transmission direction is reversed? For direct $p$ excitation, Eqs.~\eqref{eq:responsefunctions} and \eqref{eq:population} show that the pump field and the local response at the Raman sidebands depend on $\phi$ only through $\cos\phi$ in $D(\omega)$. Thus, opposite phases give the same $P_{\mathrm{th},p}$ even though the transmission contrast changes sign, so switching ports at fixed power requires two phases with different values of $\cos\phi$. To enhance the phase dependence of $P_{\mathrm{th},p}$, we tune the optical cavity into resonance with the pump at point S in Fig.~\ref{fig:phase}(b), which strengthens the field returning to the nanogap through the optical cavity. The two phases in Table~\ref{tab:port_switching} now select opposite inputs over a common power interval of about $0.91$ to $3.71\,\mu\mathrm W$: only $a$ excitation exceeds threshold at $-\pi/8$, whereas only $p$ excitation does so at $5\pi/8$. At $1.80\,\mu\mathrm W$, the larger phonon population and the correlation closer to unity both shift from the optical to the plasmonic input. Equal multiples of threshold at different phases need not give equal occupations, since changing $\phi$ also shifts the hybrid resonances sampled by the Raman sidebands.

\begin{table}[!htbp]
\caption{Phase control of the excitation port at S. The thresholds follow from linear stability analysis. The mean phonon number $n_b$ and equal-time correlation $g_b^{(2)}(0)$ are obtained from the nonlinear master equation at $300\,\mathrm K$ with each input driven separately at $P=1.80\,\mu\mathrm W$ (Appendix~\ref{app:quantumbenchmark}). Here $\Delta_a=\Delta_c=0$, $\Delta_p=0.9\omega_b$, $N=1000$, and $\rho=1$.}
\label{tab:port_switching}
\centering
\begin{ruledtabular}
\begin{tabular}{ccccc}
Loop phase $\phi$ & Input $s$ & $P_{\mathrm{th},s}$ ($\mu\mathrm W$) & $n_b$ & $g_b^{(2)}(0)$\\
\hline
$-\pi/8$ & $a$ & 0.90 & 13.9 & 1.06\\
$-\pi/8$ & $p$ & 3.71 & 0.85 & 1.84\\
$5\pi/8$ & $a$ & 3.97 & 0.58 & 1.67\\
$5\pi/8$ & $p$ & 0.91 & 5.0 & 1.15\\
\end{tabular}
\end{ruledtabular}
\end{table}

\subsection{Auxiliary cavity and experimental considerations}\label{sec:auxiliary}

\begin{figure*}[tbp]
\centering
\includegraphics[width=.94\textwidth]{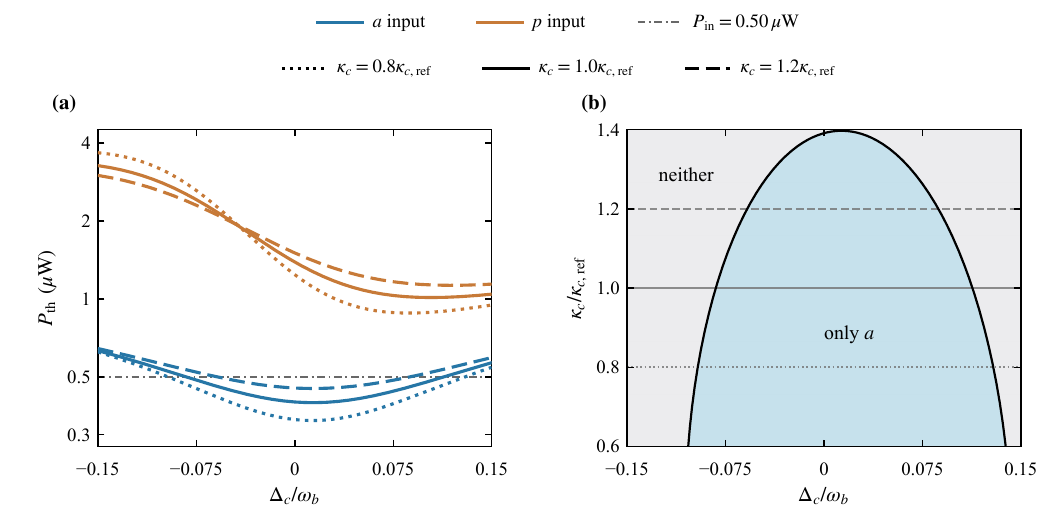}
\caption{Auxiliary-cavity dependence of phonon laser thresholds. (a) Threshold powers for separate $a$ (blue) and $p$ (orange) excitation versus auxiliary detuning. Dotted, solid, and dashed curves correspond to $\kappa_c/\kappa_{c,\mathrm{ref}}=0.8$, 1.0, and 1.2, respectively. The gray dash-dotted horizontal line marks $P_{\mathrm{in}}=0.50\,\mu\mathrm W$. (b) Regions at this same power: blue (``only $a$'') denotes $P_{\mathrm{th},a}<P_{\mathrm{in}}<P_{\mathrm{th},p}$; gray (``neither'') denotes that both separately driven inputs remain below their thresholds. The black boundary satisfies $P_{\mathrm{th},a}=P_{\mathrm{in}}$, while $P_{\mathrm{th},p}>P_{\mathrm{in}}$ throughout the displayed domain. Horizontal cuts correspond to the linewidths in (a), with matching line styles. We use $\phi=-\pi/2$, $\kappa_{c,\mathrm{ref}}=0.23\omega_b$, $N=1000$, and the reference detunings W. The couplings $J$, $J_a$, $J_p$, and external decay rates are held fixed. Other parameters are as in Fig.~\ref{fig:phase}.}
\label{fig:auxiliary}
\end{figure*}

The indirect path depends on both the resonance frequency and the linewidth of the auxiliary cavity. To examine how these parameters affect selective excitation, we use the optical and plasmonic detunings of W, set $\phi=-\pi/2$, and hold the three optical couplings fixed. Broadening the auxiliary resonance changes both the amplitude and the phase of the field that returns to $p$. For direct $p$ excitation this increases the pump population at large negative auxiliary detunings but reduces it near resonance, accounting for the crossings of the threshold curves in Fig.~\ref{fig:auxiliary}(a), whereas the pump entering through $a$ also depends on interference between the two transfer paths so that its threshold curves remain ordered. At $0.50\,\mu\mathrm W$, direct $p$ excitation remains below threshold throughout Fig.~\ref{fig:auxiliary}(b), and the boundary therefore follows $P_{\mathrm{th},a}=P$. Increasing $\kappa_c$ weakens the indirect path near resonance, narrowing the interval for selective excitation while keeping it open even at $1.2\kappa_{c,\mathrm{ref}}$.

Hybrid cavity--antenna systems have demonstrated sideband-selective Raman enhancement in molecular nanogaps~\cite{Shlesinger2021,Shlesinger2023}. A broad Fabry--P\'erot resonance could provide the auxiliary mode $c$. For a related geometry, a fit to the calculated optical response gave a cavity--antenna coupling of $3.5\,\mathrm{THz}$~\cite{Shlesinger2023}, compared with $J_p/2\pi=6\,\mathrm{THz}$ used here. Two coherent control fields can set the phase of the $a$--$c$ coupling via a detuned intermediate mode~\cite{ChenConversion2021,Herrmann2022}. As verified in Appendix~\ref{app:phaseimplementation}, the full four-mode model preserves the port selection at both phases in Table~\ref{tab:port_switching} after compensation for the induced frequency shifts and losses. The required conversion rate $|\lambda_j|/2\pi\simeq5.7\,\mathrm{THz}$ remains to be demonstrated in this geometry and can be relaxed by reducing $J_a$ together with $J$ at fixed $\rho$, as discussed in Appendix~\ref{app:phaseimplementation}. All incident powers refer to the signal pump alone.

\section{Conclusion}\label{sec:conclusion}
In conclusion, we have shown how interference between two optical paths controls the excitation of a molecular phonon laser. Resonant buildup in the narrow cavity favors optical excitation even at a reciprocal phase. At auxiliary resonance, the transmission contrast quantifies the change in the threshold ratio relative to this reference. The lowest threshold can occur at a different phase because it also depends on the enhancement of Stokes scattering.

Collective coupling lowers both thresholds in proportion to $1/N$ while preserving their ratio. Switching the above-threshold response between ports at fixed power requires a phase change that also modifies the local field under direct plasmonic excitation. At room temperature, the selected input yields a larger phonon population with weaker bunching. At auxiliary resonance, the weak-probe transmission contrast and the reciprocal threshold ratio together predict how to rescale the pump power to recover the same nonlinear phonon statistics through the other port at fixed phase.

\begin{acknowledgments}
This work was supported by the Natural Science Foundation of Jilin Province (Grant No. 20240101013JC), the National Natural Science Foundation of China (Grant Nos. 62475226, 62101479, 62665015, 62671543, and 12375020), the Young Talents Support Project of the Association of Science and Technology of Jilin Province (Grant No. QT202425), and the Scientific Research Project of the Department of Education of Jilin Province (Grant No. JJKH20262203BS).
\end{acknowledgments}

\section*{Data availability}
The data supporting the findings of this study are included in the article. Numerical data and simulation scripts are available from the corresponding authors upon reasonable request.

\appendix
\section{Optical response and threshold calculation}\label{app:gain}
Let $\boldsymbol u_o=(\delta a,\delta p,\delta c)^T$ collect the optical fluctuations. With $\boldsymbol e_p=(0,1,0)^T$, their frequency-domain equations are
\begin{align}
\boldsymbol M(\omega)\boldsymbol u_o(\omega)
&=i\mathcal G\boldsymbol e_p X_B(\omega)+\boldsymbol\xi(\omega),\nonumber\\
\boldsymbol M(\omega)&=
\begin{pmatrix}
z_a&iJ&iJ_a\\
iJ&z_p&iJ_pe^{-i\phi}\\
iJ_a&iJ_pe^{i\phi}&z_c
\end{pmatrix}.
\label{eq:opticalmatrix}
\end{align}
Here $z_j=z_j(\omega)$ and $\boldsymbol\xi$ collects the optical reservoir noises. The determinant and plasmonic cofactor of $\boldsymbol M$ are $D$ and $U$, respectively. The stationary fields obey $(\bar a,\bar p,\bar c)^T=\boldsymbol M^{-1}(0)(\varepsilon_a,\varepsilon_p,0)^T$. We omit $s$ for relations common to both inputs.

Transmission coefficients are evaluated at $\widetilde\Delta_p=\Delta_p$. The response coefficients relating excitation of one optical mode to the field in the other are
\begin{align}
\chi_{pa}(\omega)&=-\frac{iJz_c(\omega)+J_aJ_pe^{-i\phi}}{D(\omega)},\nonumber\\
\chi_{ap}(\omega)&=-\frac{iJz_c(\omega)+J_aJ_pe^{i\phi}}{D(\omega)}.
\label{eq:crossresponse}
\end{align}
The external-port transmissions at the pump frequency are
\begin{align}
T_{a\to p}&=\kappa_{a,\mathrm{ex}}\kappa_{p,\mathrm{ex}}|\chi_{pa}(0)|^2,\nonumber\\
T_{p\to a}&=\kappa_{a,\mathrm{ex}}\kappa_{p,\mathrm{ex}}|\chi_{ap}(0)|^2.
\label{eq:transmissions}
\end{align}
At $\Delta_c=0$, the common denominator cancels from the contrast, giving Eq.~\eqref{eq:contrast}.

Interference between $iJz_c(0)$ and $J_aJ_pe^{-i\phi}$ determines the numerator of $R_{\mathrm{th}}$. Its extrema are
\begin{equation}
R_{\max,\min}=\frac{\kappa_{a,\mathrm{ex}}}{\kappa_{p,\mathrm{ex}}}
\frac{[J|z_c(0)|\pm J_aJ_p]^2}{|U(0)|^2}.
\label{eq:selectivitybounds}
\end{equation}
The maximum occurs at $\phi=-\arg[iJz_c(0)]$ modulo $2\pi$. A power interval where only $a$ excitation exceeds threshold requires $R_{\max}>1$ and positive mechanical gain from the Stokes--anti-Stokes imbalance. For $\Delta_c=0$ and $\Gamma=J$, $R_{-\pi/2}=2R_0=2R_\pi$. Off auxiliary resonance, maximizing $R_{\mathrm{th}}$ and suppressing reverse transmission can require different phases.

Let $\eta=2g_N^2\omega_b/(\omega_b^2+\gamma^2/4)$ and evaluate $D^{(0)}$ at $\widetilde\Delta_p=\Delta_p$. Substituting $D(0)=D^{(0)}(0)-i\eta n_pU(0)$ into Eq.~\eqref{eq:population} gives the self-consistent cubic equation for $n_p$:
\begin{equation}
n_p\left|D^{(0)}(0)-i\eta n_pU(0)\right|^2
=\frac{\kappa_{s,\mathrm{ex}}P}{\hbar\omega_L}|L_s|^2.
\label{eq:cubic}
\end{equation}
The nonnegative real solution connected to the zero-power state is unique over the scanned parameter domain.

The radiation-pressure contribution to $\delta\dot B$ is $iF_{\mathrm{rad}}$. Substituting Eq.~\eqref{eq:chipp}, we express $F_{\mathrm{rad}}$ in angular-frequency units as
\begin{align}
F_{\mathrm{rad}}(\omega)&\equiv\mathcal G^*\delta p(\omega)+\mathcal G\delta p^\dagger(\omega)\nonumber\\
&=i|\mathcal G|^2[\chi_{pp}(\omega)-\chi_{pp}^*(-\omega)]X_B(\omega)\nonumber\\
&\quad+F_{\mathrm{opt}}(\omega),
\label{eq:backaction}
\end{align}
where $F_{\mathrm{opt}}$ contains the optical noise contributions. Combining the equations for $\delta B$ and $\delta B^\dagger$ gives the denominator of the effective mechanical susceptibility,
\begin{align}
\mathcal D_m(\omega)={}&\omega_b^2+(\gamma/2-i\omega)^2\nonumber\\
&-2i\omega_b|\mathcal G|^2
[\chi_{pp}(\omega)-\chi_{pp}^*(-\omega)].
\label{eq:mechanicalresponse}
\end{align}
For complex $\omega$, the conjugate response denotes the analytic continuation $[\chi_{pp}(-\omega^*)]^*$. The complex frequency $\omega_m$ satisfies $\mathcal D_m(\omega_m)=0$, with $\lambda_m=-i\omega_m$. The real part of $\omega_m$ gives the oscillation frequency, and its imaginary part determines decay or growth. Expanding near the unperturbed vibrational frequency gives
\begin{align}
\omega_m&\simeq\omega_b+\delta\omega_b-i(\gamma-G^{\mathrm{an}})/2,\nonumber\\
\delta\omega_b&\simeq|\mathcal G|^2\operatorname{Im}
[\chi_{pp}(\omega_b)+\chi_{pp}(-\omega_b)],
\label{eq:springgain}
\end{align}
with $G^{\mathrm{an}}$ given by Eq.~\eqref{eq:analyticalgain}. The expansion applies when the optical response varies negligibly over the spring shift and effective mechanical linewidth~\cite{Aspelmeyer2014}.

At threshold, $\omega_m=\Omega$ is real, so the net mechanical damping rate is zero. With $X=|\mathcal G|^2=g_N^2n_p$, the real and imaginary parts of Eq.~\eqref{eq:mechanicalresponse} give
\begin{align}
0={}&\omega_b^2+\gamma^2/4-\Omega^2\nonumber\\
&+2\omega_bX\operatorname{Im}[\chi_{pp}(\Omega)+\chi_{pp}(-\Omega)],\nonumber\\
\gamma\Omega={}&2\omega_bX\operatorname{Re}
[\chi_{pp}(-\Omega)-\chi_{pp}(\Omega)].
\label{eq:exactthreshold}
\end{align}
The susceptibilities include $\widetilde\Delta_p=\Delta_p+2\omega_bX/(\omega_b^2+\gamma^2/4)$. Solving for $X_{\mathrm{th}}$ and $\Omega_{\mathrm{th}}$ and using the stationary response yields
\begin{equation}
P_{\mathrm{th},s}
=\frac{\hbar\omega_LX_{\mathrm{th}}}{g_N^2\kappa_{s,\mathrm{ex}}}
\left|\frac{D(0;X_{\mathrm{th}})}{L_s}\right|^2.
\label{eq:thresholdpower}
\end{equation}
The critical $X_{\mathrm{th}}$ is common to both inputs at fixed optical parameters. Their required powers differ through $L_s$ and the external decay rate. If $L_s=0$, that input does not populate $p$ and has no finite threshold.

We analyze the stability of the stationary solution in the basis
\[
\boldsymbol u=(\delta a,\delta p,\delta c,\delta B,\delta a^\dagger,\delta p^\dagger,\delta c^\dagger,\delta B^\dagger)^T,
\]
with drift matrix
\begin{equation}
\dot{\boldsymbol u}=\mathsf A\boldsymbol u+\boldsymbol\xi_{\mathrm{tot}},\qquad
\mathsf A=\begin{pmatrix}\mathsf V&\mathsf W\\\mathsf W^*&\mathsf V^*\end{pmatrix}.
\label{eq:fulldrift}
\end{equation}
Here $\boldsymbol\xi_{\mathrm{tot}}$ collects the reservoir noises. The block $\mathsf V$ couples the annihilation-operator fluctuations to one another, whereas $\mathsf W$ couples them to the creation-operator fluctuations. With $m_j=i\widetilde\Delta_j-\kappa_j/2$ and $m_B=-i\omega_b-\gamma/2$, the first block is
\begin{equation}
\mathsf V=
\begin{pmatrix}
m_a&-iJ&-iJ_a&0\\
-iJ&m_p&-iJ_pe^{-i\phi}&i\mathcal G\\
-iJ_a&-iJ_pe^{i\phi}&m_c&0\\
0&i\mathcal G^*&0&m_B
\end{pmatrix}.
\label{eq:driftV}
\end{equation}
The block $\mathsf W$ has only $\mathsf W_{24}=\mathsf W_{42}=i\mathcal G$ nonzero.
Following the pair of eigenvalues connected to the uncoupled vibration gives Eq.~\eqref{eq:gain} and the threshold in Eq.~\eqref{eq:exactthreshold}. Along this stationary branch, power increases monotonically up to the onset of mechanical instability, while the other eigenvalues remain stable.

At W for $\rho=1$, $N=1000$, and $\phi=-\pi/2$, the threshold frequency shift is of order $10^{-6}\omega_b$. Over the phase scan, Eq.~\eqref{eq:analyticalthreshold} reproduces finite thresholds within $0.01\%$. Away from near-zero gain, Eq.~\eqref{eq:analyticalgain} reproduces the gain calculated from the eigenvalue associated with the mechanical mode in Fig.~\ref{fig:phase}(c) within $0.22\%$.

At W with $\rho=1$, $N=1000$, and $\phi=-\pi/2$, increasing the intrinsic plasmonic loss at fixed external coupling raises $\kappa_p/2\pi$ from $4.6$ to $23\,\mathrm{THz}$. The optical excitation threshold then rises from $0.40$ to $3.36\,\mu\mathrm W$, while $R_{\mathrm{th}}$ remains $3.47$.

Thresholds are optimized over the common detuning domain of Fig.~\ref{fig:phase}(b), with $N=1000$, $\rho=1$, and $\Delta_c=0$. The search uses a $161\times121$ grid followed by bounded optimization from 16 initial points selected from the grid. Table~\ref{tab:detuningcomparison} lists the lowest $a$-input thresholds found. Stability was checked at 101 power samples below each threshold.

\begin{table}[!ht]
\caption{Approximate values at the lowest $a$-input thresholds within the detuning range of Fig.~\ref{fig:phase}(b). $P_{\mathrm{th},a}$ is in $\mu\mathrm W$. The threshold ratio in the last column is evaluated at the same minimum-threshold working point.}
\label{tab:detuningcomparison}
\centering
\begin{ruledtabular}
\begin{tabular}{ccccc}
$\phi/\pi$ & $\Delta_a/\omega_b$ & $\Delta_p/\omega_b$ & $P_{\mathrm{th},a}$ & $R_{\mathrm{th}}$\\
$-0.5$ & $0$ & $0.901$ & $0.232$ & $5.99$\\
$0$ & $-2.06\times10^{-3}$ & $0.901$ & $1.17$ & $2.23$\\
$1$ & $2.06\times10^{-3}$ & $0.900$ & $7.92\times10^{-2}$ & $2.23$\\
\end{tabular}
\end{ruledtabular}
\end{table}

At W and $\phi=-\pi/2$, increasing $\rho$ from $1$ to $1.27$ moves the narrow optical resonance toward the pump and reduces its linewidth. At $\widetilde\Delta_p=\Delta_p$, the complex resonance frequencies are approximately $(2.94-3.58i)\times10^{-3}\omega_b$ and $(2.56-3.18i)\times10^{-3}\omega_b$, respectively. The corresponding resonance linewidths are approximately $7.2\times10^{-3}\omega_b$ and $6.4\times10^{-3}\omega_b$.

\section{Generation of the coupling phase}\label{app:phaseimplementation}
We apply phase control to the weaker $a$--$c$ link. Defining $C=e^{-i\phi}c$ rewrites the auxiliary coupling terms in Eq.~\eqref{eq:H} as $J_a e^{-i\phi}C^\dagger a+J_pC^\dagger p+\hc$ This change leaves $a$, $p$, and their drives unchanged. Phase-controlled frequency conversion generates complex optical couplings~\cite{Fang2012,Tzuang2014,Schmidt2015}. In three coupled lithium niobate resonators, Herrmann et al.~\cite{Herrmann2022} controlled interference between direct and two-step frequency conversion by varying the relative phase of two radiofrequency tones at $2.63$ and $5.26\,\mathrm{GHz}$. Optical sum-frequency conversion has also been demonstrated in periodically poled lithium niobate microrings~\cite{ChenConversion2021}. In our model, two control fields couple $a$ and $C$ to an off-resonant intermediate mode $d$. With conversion rates $\lambda_j=|\lambda_j|e^{i\theta_j}$ ($j=a,c$), the effective frequency-conversion Hamiltonian is
\begin{equation}
H_{\mathrm{ctl}}/\hbar=e^{-i\Omega_{\mathrm{ctl}}t}d^\dagger(\lambda_a a+\lambda_c C)+\hc
\label{eq:conversioncontrol}
\end{equation}
Rotating the signal modes at $\omega_L$ and $d$ at $\omega_L+\Omega_{\mathrm{ctl}}$ gives $\delta_d d^\dagger d+d^\dagger\mathcal F_d+\mathcal F_d^\dagger d$, where $\delta_d=\omega_d-\omega_L-\Omega_{\mathrm{ctl}}$ and $\mathcal F_d=\lambda_a a+\lambda_c C$. For the decay rate $\kappa_d$ of the intermediate mode, define $D_d=\delta_d^2+(\kappa_d/2)^2$. Virtual excitation of $d$, with $|\lambda_j|/|\delta_d|\ll1$, yields
\begin{align}
H_{\mathrm{corr}}/\hbar&=-\frac{\delta_d}{D_d}\mathcal F_d^\dagger\mathcal F_d,\nonumber\\
J_ae^{-i\phi}&=-\frac{\delta_d\lambda_c^*\lambda_a}{D_d}.
\label{eq:effectivephaselink}
\end{align}
For $\delta_d>0$, $\phi=\theta_c-\theta_a+\pi$ modulo $2\pi$. The two conversion steps preserve the signal frequency and retain the relative control phase. Rephasing $C$ recovers the convention of Eq.~\eqref{eq:H}.

The induced shifts $\delta\omega_j=-\delta_d|\lambda_j|^2/D_d$ are included in the detunings. For $|\lambda_a|=|\lambda_c|$, the shifts have magnitude $J_a=2\pi\times330\,\mathrm{GHz}$. The reservoir of the intermediate mode $d$ also induces
\begin{equation}
\dot\varrho\big|_d=\frac{\kappa_d}{D_d}\mathcal D[\mathcal F_d]\varrho.
\label{eq:couplercorrelatedloss}
\end{equation}
The diagonal contributions, $\kappa_{j,\mathrm{ind}}=\kappa_d|\lambda_j|^2/D_d$, are included in the total cavity decay rates. The cross terms in Eq.~\eqref{eq:couplercorrelatedloss} describe correlated loss and reservoir fluctuations.

For a numerical comparison with the effective model, we take $\delta_d=5\omega_b$, $\kappa_d=10^{-3}\omega_b$, and $|\lambda_a|=|\lambda_c|=\sqrt{J_aD_d/\delta_d}$. At this detuning, realizing $J_a/2\pi=330\,\mathrm{GHz}$ requires $|\lambda_j|/2\pi\simeq5.7\,\mathrm{THz}$ and induces a decay rate $\kappa_{j,\mathrm{ind}}/2\pi=66\,\mathrm{MHz}$. Reducing $J_a$ relaxes this requirement as $|\lambda_j|\propto\sqrt{J_a}$, but also reduces $\Gamma$ in direct proportion to $J_a$ when the other parameters are fixed.

We retain $d$ in the optical response and mechanical stability calculations. At W and $\phi=0,\pm\pi/2,\pi$, the susceptibility $\chi_{pp}(\omega)$ agrees with the effective three-mode result to within $1\%$ at $\omega=0,\pm\omega_b$. At these phases the finite thresholds of the effective model are reproduced to the same accuracy after including the induced shifts and decay rates. For conversion rates proportional to the control field amplitudes, a common static change of $\pm1\%$ in the two control intensities shifts $P_{\mathrm{th},a}$ to $0.38$--$0.42\,\mu\mathrm W$ at W and $\phi=-\pi/2$ with the original frequency compensation. At S we retain the same compensation and evaluate the thresholds for the two inputs at $-\pi/8$ and $5\pi/8$. The four thresholds differ from their three-mode values in Table~\ref{tab:port_switching} by less than $0.05\%$.

\section{Nonlinear Raman scattering and phonon statistics}\label{app:quantumbenchmark}
We compare scattering rates for the two inputs to lowest order in incident power, $P\to0$, retaining the full dependence on the nonlinear Raman coupling $g_N$. The scattering calculation uses the single-photon optical subspace. Let $H_o$ be the single-photon optical Hamiltonian, with diagonal entries $-\hbar\Delta_j$ and couplings from Eq.~\eqref{eq:H}. In the basis $|j,m\rangle$, $j$ labels the optical mode and $m$ the vibrational occupation. The effective Hamiltonian and its resolvent, which determines the single-photon scattering amplitudes, are
\begin{align}
H_{\mathrm{eff}}^{(1)}/\hbar={}&H_o/\hbar\otimes I+I\otimes\omega_b B^\dagger B\nonumber\\
&-g_N|p\rangle\langle p|\otimes(B+B^\dagger)\nonumber\\
&-\frac{i}{2}\sum_{j=a,p,c}\kappa_j|j\rangle\langle j|\otimes I,\\
\mathcal R^{(n)}={}&\big[n\omega_b I-H_{\mathrm{eff}}^{(1)}/\hbar\big]^{-1}.
\end{align}
Here $I$ is the identity in the indicated space. A photon enters mode $s$ without changing the initial phonon number $n$. Propagation and optical decay give the inelastic scattering rate to lowest order in incident power~\cite{Nunnenkamp2012}
\begin{equation}
W_{n\to m}^{(s)}=
|\varepsilon_s|^2\sum_{j=a,p,c}\kappa_j
\left|\langle j,m|\mathcal R^{(n)}|s,n\rangle\right|^2,\quad m\ne n.
\label{eq:quantumRamanbenchmark}
\end{equation}
The sum includes external and intrinsic losses. Mechanical relaxation is neglected during photon propagation. These rates describe scattering from a specified initial phonon state. The finite-drive statistics in Fig.~\ref{fig:statistics} include thermal excitation and relaxation at $300\,\mathrm K$ through Eq.~\eqref{eq:masterstatistics}.

Eliminating $a$ and $c$ from the equations for the initial phonon state gives the effective drive on $p$, $\varepsilon_p-[L_a/U(0)]\varepsilon_a$. This drive multiplies the subsequent inelastic scattering amplitudes, giving
\begin{equation}
\frac{W_{n\to m}^{(a)}}{W_{n\to m}^{(p)}}
=\frac{\kappa_{a,\mathrm{ex}}|L_a|^2}{\kappa_{p,\mathrm{ex}}|U(0)|^2},\qquad m\ne n.
\label{eq:quantuminjectionratio}
\end{equation}
The nonlinear interaction therefore preserves the ratio of the Raman scattering rates for the two excitation ports. At W for $N=1000$ and $\phi=-\pi/2$, this ratio is approximately $3.47$.

To expand the Stokes amplitude to first order in $g_N$, we define $\mathcal R_o(\omega)=[\omega I-H_o/\hbar+i\operatorname{diag}(\kappa_j)/2]^{-1}$. The Stokes amplitude at this order is
\[
\mathcal R^{(n)}_{j,n+1;s,n}=-g_N\sqrt{n+1}\,\mathcal R_{o,jp}(-\omega_b)\mathcal R_{o,ps}(0)+O(g_N^3).
\] With the optical susceptibility
\[
\boldsymbol\chi^{(0)}(\omega)=[\boldsymbol M^{(0)}(\omega)]^{-1}=i\mathcal R_o(\omega),
\]
the identity $\sum_j\kappa_j|\mathcal R_{o,jp}(\omega)|^2=2\operatorname{Re}\chi_{pp}^{(0)}(\omega)$ gives
$W_{n\to n+1}=(n+1)A_++O(g_N^4)$ and $W_{n\to n-1}=nA_-+O(g_N^4)$, where $A_\pm=2g_N^2n_p^{(0)}\operatorname{Re}\chi_{pp}^{(0)}(\mp\omega_b)$ and $n_p^{(0)}$ is the pump photon number evaluated at $\widetilde\Delta_p=\Delta_p$. At leading order in $g_N$, $A_+-A_-$ recovers Eq.~\eqref{eq:analyticalgain} as $P\to0$.

Table~\ref{tab:quantumrates} compares these coefficients with nonlinear scattering.
\begin{table}[t]
\caption{Slopes of weak-drive Raman rates with incident power, in units of $\omega_b/\mu\mathrm W$, at W for $N=1000$ and $\phi=-\pi/2$.}
\label{tab:quantumrates}
\centering
\begin{ruledtabular}
\begin{tabular}{lcc}
Coefficient & $a$ input & $p$ input\\
$A_+$ & $1.25\times10^{-3}$ & $3.62\times10^{-4}$\\
$A_-$ & $6.01\times10^{-6}$ & $1.73\times10^{-6}$\\
$W_{0\rightarrow1}$ & $1.09\times10^{-3}$ & $3.13\times10^{-4}$\\
$W_{1\rightarrow0}$ & $5.11\times10^{-6}$ & $1.47\times10^{-6}$\\
$W_{1\rightarrow2}/2$ & $9.66\times10^{-4}$ & $2.79\times10^{-4}$\\
\end{tabular}
\end{ruledtabular}
\end{table}
The $0\to1$ and $(1\to2)/2$ Stokes coefficients are approximately $13\%$ and $23\%$ below their lowest-order coupling values, respectively, showing that the scattering coefficients depend on the initial phonon number. For $N=100$, $500$, $1000$, and $5000$, the nonlinear $0\to1$ Stokes rates are approximately $99\%$, $93\%$, $87\%$, and $42\%$ of their lowest-order values, respectively.

Increasing $m_{\max}$ from $12$ to $16$ changes the nonlinear rate coefficients for the three transitions listed above by less than $10^{-12}$ in relative terms. Reducing $g_N$ by a factor of $100$ recovers the lowest-order Stokes coefficients within $3\times10^{-3}\%$.

At finite drive the port dependence can be isolated exactly by an optical displacement. Let $a=a'+\alpha$ and $c=c'+\zeta$, where $z_a(0)\alpha+iJ_a\zeta=\varepsilon_a$ and $z_c(0)\zeta+iJ_a\alpha=0$. Substitution into Eq.~\eqref{eq:masterstatistics} leaves the Raman interaction unchanged and gives a single drive on $p$ with amplitude
\begin{equation}
\varepsilon_{\mathrm{eff}}=\varepsilon_p-iJ\alpha-iJ_pe^{-i\phi}\zeta
=\varepsilon_p-\frac{L_a}{U(0)}\varepsilon_a.\label{eq:effdrive}
\end{equation}
A common phase rotation of the optical modes removes the phase of the drive in Eq.~\eqref{eq:effdrive}. Since the displacement acts only on the linear modes $a$ and $c$, the result also holds for a distribution of vibrational frequencies if all molecules couple only to $p$. In that case the optical factor relating the two drives is unchanged, although inhomogeneous broadening can weaken the collective enhancement and shift the threshold~\cite{Zhang2020}. For separate excitation at equal power, $|\varepsilon_{\mathrm{eff},a}|^2/|\varepsilon_{\mathrm{eff},p}|^2=R_{\mathrm{th}}$ by Eq.~\eqref{eq:thresholdratio}. Thus, at fixed loop phase, the steady-state phonon statistics obey
\begin{equation}
\begin{aligned}
n_{b,a}(P)&=n_{b,p}(R_{\mathrm{th}}P),\\
g_{b,a}^{(2)}(0;P)&=g_{b,p}^{(2)}(0;R_{\mathrm{th}}P).
\end{aligned}
\label{eq:statmap}
\end{equation}

For the finite-drive calculations, we displace the optical fields using the linear response at $g_N=0$. The nonlinear Raman interaction is retained after displacement, and the coherent pump fields are included separately from the truncated fluctuations. In Fig.~\ref{fig:statistics}(a--c), we retain the vacuum and single-excitation optical sectors and up to 64 vibrational Fock states, with mechanical density-matrix elements satisfying $|n-m|\leq8$. At $2\,\mu\mathrm W$ and $\phi=-\pi/2$ for $a$ excitation, increasing this bound from 8 to 16 or the basis from 64 to 96 vibrational states changes both $n_b$ and $g_b^{(2)}(0)$ by less than $10^{-6}$ in absolute value. At $\phi=0.4375\pi$ in panel (c), $g_b^{(2)}(0)$ remains $2.06$ with up to two optical excitations and all coherences among 16 vibrational states. Panel (d) includes up to three total optical fluctuation quanta and up to 64 vibrational Fock states, with $|n-m|\leq20$. At representative powers in panel (d), increasing the optical cutoff from two to three quanta changes $n_b$ by less than $0.3\%$ and $g_b^{(2)}(0)$ by less than $2\times10^{-4}$. For the fixed-power port-switching comparison at point S ($\Delta_a=0$, $\Delta_p=0.9\omega_b$, $N=1000$, and $P=1.80\,\mu\mathrm W$), we retain up to three total optical fluctuation quanta and $44$ vibrational Fock states with $|n-m|\leq14$. Expanding the vibrational basis to $56$ states with $|n-m|\leq18$ changes both $n_b$ and $g_b^{(2)}(0)$ by less than $10^{-5}$. Expanding the optical fluctuation space to mode-resolved sectors $n_a\leq3, n_p+n_c\leq2$ (at $\phi=-\pi/8$, $a$ input) and $n_a\leq5, n_p+n_c\leq2$ (at $\phi=5\pi/8$, $p$ input) changes $n_b$ by less than $0.8\%$ and $g_b^{(2)}(0)$ by less than $0.003$. Stationary moments give $n_b$ and $g_b^{(2)}(0)$ through Eq.~\eqref{eq:phononstatistics}.

\bibliography{Refs}
\end{document}